\documentclass[12pt]{article}
\usepackage{amsfonts}

\newtheorem{theorem}{Theorem}

\newenvironment{proof}[1][Proof]{\noindent\textbf{#1.} }{\ \rule{0.5em}{0.5em}}
\begin{document}

\title{Correlated Equilibrium: Anything Goes\thanks{%
We are grateful to Federico Echenique, Henrique de Oliveira and Rakesh Vohra
for discussions. Claude provided able research assistance.}}
\author{Yu Awaya\thanks{%
University of Tokyo, E-mail: yuawaya@gmail.com.} \ and Vijay Krishna\thanks{%
Penn State University, E-mail: vkrishna@psu.edu.}}
\date{December 13, 2026}
\maketitle

\begin{abstract}
Almost every joint distribution is a strict correlated equilibrium of a
common-interest game.
\end{abstract}

\section{Introduction}

Following Aumann (1974), a \emph{correlated equilibrium} of a finite game%
\emph{\ }$G=\left( \mathcal{S}_{i},u_{i}\right) _{i=1}^{n}$ is a probability
distribution $p\in \Delta \left( \mathcal{S}_{1}\times \mathcal{S}_{2}\times
...\times \mathcal{S}_{n}\right) $ such that for all $i$ and $s_{i}$, $%
p_{i}\left( s_{i}\right) >0$ and $s_{i}^{\prime }\neq s_{i}$ we have%
\footnote{%
We write $p_{i}\left( s_{i}\right) =\sum_{s_{-i}}p\left( s_{i},s_{-i}\right) 
$ to denote the marginal probability of $s_{i}.$ In general, we follow the
usual notational conventions: $s_{-i}\in \Pi _{j\neq i}\mathcal{S}_{j}$
denotes the components of $s\in \mathcal{S}$ except $s_{i}.$} 
\begin{equation}
E_{S_{-i}}\left[ u_{i}\left( s_{i},S_{-i}\right) \mid s_{i}\right] \geq
E_{S_{-i}}\left[ u_{i}\left( s_{i}^{\prime },S_{-i}\right) \mid s_{i}\right]
\label{corr}
\end{equation}%
where $S_{-i}$ is a random variable taking values in $\mathcal{S}_{-i}=\Pi
_{j\neq i}\mathcal{S}_{j}.$ The following interpretation is standard. A
mediator draws an $s\in \mathcal{S}$ from $p$ and privately recommends that
each player $i$ play $s_{i}.$ The distribution $p$ is a correlated
equilibrium if no player has an incentive to choose anything other than the
recommended action.

The notion of a correlated equilibrium extends that of a Nash equilibrium by
allowing players' strategies to be correlated. Every Nash equilibrium is of
course a correlated equilibrium where $p$ is a product of its marginals. It
then follows from Nash's existence theorem that every finite game has at
least one correlated equilibrium.\footnote{%
Hart and Schmeidler (1989) provide a direct proof of the existence of
correlated equilibria that does not rely on Nash's theorem.}

Here we ask a different question. Suppose we are given a joint distribution $%
p\in \Delta \left( \mathcal{S}\right) $ with strictly positive marginals. Is 
$p$ necessarily a correlated equilibrium of some game $G=\left( \mathcal{S}%
_{i},u_{i}\right) _{i=1}^{n}$? Posed in this way the answer is trivially
yes---simply choose $u_{i}\left( s\right) =0$ for all $i$ and $s\in \mathcal{%
S}$. To avoid such trivialities we ask: Is $p$ a \emph{strict} correlated
equilibrium---all the inequalities in (\ref{corr}) are strict---of some
game? Notice that if $p$ is a strict correlated equilibrium of some game
then it must be that for all $i$ and $s_{i}^{\prime }\neq s_{i},$ 
\begin{equation}
p\left( \cdot \mid s_{i}\right) \neq p\left( \cdot \mid s_{i}^{\prime
}\right)  \label{cond}
\end{equation}%
that is, the conditional distributions on $\mathcal{S}_{-i}$ must all be
distinct. Otherwise, in any correlated equilibrium in which both $s_{i}$ and 
$s_{i}^{\prime }$ are played with positive probability, $i$ would have the
same beliefs after either recommendation, so he cannot strictly prefer $%
s_{i} $ to $s_{i}^{\prime }$ when told $s_{i}$ and strictly prefer $%
s_{i}^{\prime } $ to $s_{i}$ when told $s_{i}^{\prime }$. It has recently
been shown that if $p$ satisfies condition (\ref{cond}), then there exists a
game for which $p$ is a strict correlated equilibrium (see Kizilkale et al.
2026).

In this note, we show a stronger result: if $p$ satisfies (\ref{cond}), then
there exists a game with \textbf{common interests}---players' payoff
functions are identical---for which $p$ is a strict correlated equilibrium.

\section{Result}

\begin{theorem}
\label{main}Suppose $p$ is a joint distribution over $\mathcal{S}_{1}\times 
\mathcal{S}_{2}\times ...\times \mathcal{S}_{n}$ such that all marginal
probabilities $p_{i}\left( s_{i}\right) >0.$ If for all $i$ and $%
s_{i}^{\prime }\neq s_{i},$ 
\begin{equation}
p\left( \cdot \mid s_{i}\right) \neq p\left( \cdot \mid s_{i}^{\prime
}\right)  \label{cond1}
\end{equation}%
then $p$ is a \textbf{strict} correlated equilibrium of a \textbf{%
common-interest} game $G=\left( \mathcal{S}_{i},u\right) _{i=1}^{n}$.
\end{theorem}

\begin{proof}
Let%
\begin{equation}
L\left( s\right) =\frac{p\left( s\right) }{\prod_{j=1}^{n}p_{j}%
\left( s_{j}\right) }  \label{defL(s)}
\end{equation}%
and let%
\[
h_{j}\left( s_{j}\right) =E_{S_{-j}}\left[ L\left( s_{j},S_{-j}\right) \mid
S_{j}=s_{j}\right] . 
\]

Define the payoff function $u:\mathcal{S}\rightarrow \mathbb{R}$ by 
\[
u\left( s\right) =L\left( s\right) -\frac{1}{2}\sum_{j=1}^{n}h_{j}%
\left( s_{j}\right) . 
\]

We claim that $p$ is a strict correlated equilibrium of the game with
identical payoffs $G=\left( \mathcal{S}_{i},u\right) .$

Player $i$'s expected payoff from playing $t_{i}$ when recommended $s_{i}$
is:%
\begin{eqnarray}
E_{S_{-i}}\left[ u\left( t_{i},S_{-i}\right) \mid S_{i}=s_{i}\right]
&=&E_{S_{-i}}\left[ L\left( t_{i},S_{-i}\right) \mid S_{i}=s_{i}\right]
\label{play t_i1} \\
&&-\frac{1}{2}E_{S_{-i}}\left[ h_{i}\left( t_{i}\right)
+\sum_{j\neq i}h_{j}\left( S_{j}\right) \mid S_{i}=s_{i}\right] .
\label{play t_i2}
\end{eqnarray}

Define the vector $\mathbf{w}\left( s_{i}\right) \in \mathbb{R}^{%
\mathcal{S}_{-i}}$ with components%
\[
w_{s_{-i}}\left( s_{i}\right) =\frac{p\left( s_{-i}\mid s_{i}\right) }{\sqrt{%
\prod_{j\neq i}p_{j}\left( s_{j}\right) }} 
\]%
(Note that $\mathbf{w}\left( s_{i}\right) $ is not a probability
distribution.)

Now (\ref{play t_i1}) is%
\begin{eqnarray*}
E_{S_{-i}}\left[ L\left( t_{i},S_{-i}\right) \mid S_{i}=s_{i}\right] 
&=&\sum_{s_{-i}}\frac{p\left( t_{i},s_{-i}\right) }{p_{i}\left( t_{i}\right)
\prod_{j\neq i}p_{j}\left( s_{j}\right) }p\left( s_{-i}\mid
s_{i}\right)  \\
&=&\sum_{s_{-i}}\frac{p\left( s_{-i}\mid t_{i}\right) p\left( s_{-i}\mid
s_{i}\right) }{\prod_{j\neq i}p_{j}\left( s_{j}\right) } \\
&=&\sum_{s_{-i}}\frac{p\left( s_{-i}\mid s_{i}\right) }{\sqrt{%
\prod_{j\neq i}p_{j}\left( s_{j}\right) }}\frac{p\left( s_{-i}\mid
t_{i}\right) }{\sqrt{\prod_{j\neq i}p_{j}\left( s_{j}\right) }} \\
&=&\sum_{s_{-i}}w_{s_{-i}}\left( s_{i}\right) w_{s_{-i}}\left( t_{i}\right) 
\\
&=&\mathbf{w}\left( s_{i}\right) \cdot \mathbf{w}\left( t_{i}\right) 
\end{eqnarray*}%
while the expression in (\ref{play t_i2})%
\begin{eqnarray*}
&&E_{S_{-i}}\left[ h_{i}\left( t_{i}\right) +\sum_{j\neq
i}h_{j}\left( S_{j}\right) \mid S_{i}=s_{i}\right] \\ &=&h_{i}\left(
t_{i}\right) +E_{S_{-i}}\left[ \sum_{j\neq i}h_{j}\left(
S_{j}\right) \mid S_{i}=s_{i}\right]  \\
&=&E_{S_{-i}}\left[ L\left( t_{i},S_{-i}\right) \mid S_{i}=t_{i}\right]
+E_{S_{-i}}\left[ \sum_{j\neq i}h_{j}\left( S_{j}\right) \mid
S_{i}=s_{i}\right]  \\
&=&\mathbf{w}\left( t_{i}\right) \cdot \mathbf{w}\left( t_{i}\right)
+E_{S_{-i}}\left[ \sum_{j\neq i}h_{j}\left( S_{j}\right) \mid
S_{i}=s_{i}\right] .
\end{eqnarray*}%
Note that the second term in the expression above depends only on the
recommendation $s_{i}$ and not on the choice $t_{i}.$ Denote this term by $%
C\left( s_{i}\right) .$

The payoff from playing $t_{i}$ when the recommendation is $s_{i}$ is%
\[
\mathbf{w}\left( s_{i}\right) \cdot \mathbf{w}\left( t_{i}\right) -%
\frac{1}{2}\mathbf{w}\left( t_{i}\right) \cdot \mathbf{w}\left(
t_{i}\right) -\frac{1}{2}C\left( s_{i}\right) 
\]%
while the payoff from following the recommendation is%
\[
\frac{1}{2}\mathbf{w}\left( s_{i}\right) \cdot \mathbf{w}\left(
s_{i}\right) -\frac{1}{2}C\left( s_{i}\right) . 
\]

The payoff difference from playing the recommended strategy $s_{i}$ versus
playing $t_{i}\neq s_{i}$ is%
\begin{eqnarray*}
&&\frac{1}{2}\mathbf{w}\left( s_{i}\right) \cdot \mathbf{w}\left(
s_{i}\right) +\frac{1}{2}\mathbf{w}\left( t_{i}\right) \cdot \mathbf{%
w}\left( t_{i}\right) -\mathbf{w}\left( s_{i}\right) \cdot \mathbf{w}%
\left( t_{i}\right) \\
&=&\frac{1}{2}\left\Vert \mathbf{w}\left( s_{i}\right) -\mathbf{w}%
\left( t_{i}\right) \right\Vert ^{2} \\
&>&0
\end{eqnarray*}%
as long as 
\[
\mathbf{w}\left( s_{i}\right) \neq \mathbf{w}\left( t_{i}\right) 
\]%
which is equivalent to: there exists an $s_{-i}$ such that%
\[
\frac{p\left( s_{-i}\mid s_{i}\right) }{\sqrt{\prod_{j\neq
i}p_{j}\left( s_{j}\right) }}\neq \frac{p\left( s_{-i}\mid t_{i}\right) }{%
\sqrt{\prod_{j\neq i}p_{j}\left( s_{j}\right) }} 
\]%
that is, the condition (\ref{cond1}).
\end{proof}

\section{Remarks}

Consider the following scenario. A vector of "types" $s\in \mathcal{S}$ is
drawn from $p$ and player $i$ learns his private type $s_{i}.$ After
learning $s_{i},$ player $i$ has a true belief (a probabilistic forecast) $%
p\left( \cdot \mid s_{i}\right) $ over $\mathcal{S}_{-i}$ but is free to
report any belief of the form $p\left( \cdot \mid t_{i}\right) .$ Put in
this framework this is the same as the problem of eliciting the true beliefs
of $i.$ It is well-known that many different \emph{scoring rules} can
provide incentives to $i$ to truthfully reveal his true type $s_{i}$. If we
choose appropriate scoring rules, possibly a different one for each player,
the resulting game where players' payoffs are the scores will have $p$ as a
correlated equilibrium (see Kizilkale, et al. 2026).

Theorem \ref{main} shows something stronger. It is possible to choose a
scoring rule that is the \emph{same} across players and so the resulting
game is a common-interest game that has $p$ as a correlated equilibrium. The
proof shows that a modified quadratic scoring rule is adequate.


\begin{thebibliography}{9}
\bibitem{Aumann} Aumann, Robert J. "Subjectivity and correlation in
randomized strategies." \emph{Journal of Mathematical Economics} 1, no. 1
(1974): 67--96.


\bibitem{Hart Schmeidler} Hart, Sergiu, and David Schmeidler. "Existence of
correlated equilibria." \emph{Mathematics of Operations Research} 14, no. 1
(1989): 18--25.


\bibitem{KRV} Kizilkale, Can, Anthony Rodriguez, and Rakesh Vohra. "Which
Probability Measures are Strict Correlated Equilibria?." Games and Economic
Behavior 159, (2026):.442--443.
\end{thebibliography}
\end{document}